%% file: main.tex
\documentclass[sigconf,screen,nonacm]{acmart}
\setcopyright{none}
\usepackage{booktabs}
\usepackage{adjustbox}   %
\usepackage{multirow}
\usepackage{xspace}
\usepackage{tikz}       %
\usepackage[capitalise,nameinlink]{cleveref}
\newif\ifshowtodos \showtodosfalse       %
\newif\ifshowdiscuss \showdiscussfalse    %
\input{macros}


\begin{document}
\title{Characterizing Responsiveness in Interactive World Model Serving}
\input{authors}

\begin{abstract}
Interactive world models, which generate a world as video while a player or an agent acts in it, are moving into games, agent training, and robotics.
Their serving is judged by throughput, which developers raise by adding GPUs per session.
A session at the native frame rate of its video can still respond slowly, however, because the model applies a new action only at the boundary between the chunks that it generates.
This paper characterizes the action-to-frame latency and throughput of four open models on NVIDIA H100 GPUs, from the kernels of one chunk to sessions driven by recorded user input.
The chunk sets both metrics.
A finer chunk shortens both the wait for a boundary and the render time, but lowers throughput, because its per-chunk overhead recurs more often.
This trade-off matters because users change their actions faster than a released chunk size applies them.
Added GPUs supply the throughput that a finer chunk spends, but they help different terms: a separate decoder GPU mainly removes decoding from the wait, whereas splitting the generative network also speeds up the render time.
For a model that supports several chunk sizes, choosing the size together with the GPUs meets a latency target with fewer GPUs than keeping the released size.
\end{abstract}
\maketitle

\input{sec1_introduction}
\input{sec2_background}
\input{sec3_methodology}
\input{sec4_pipeline}
\input{sec5_serving}
\input{sec6_target}
\input{sec7_discussion}
\input{sec8_related_work}
\input{sec9_conclusion}

\bibliographystyle{ACM-Reference-Format}
\bibliography{refs}

\end{document}

%% file: macros.tex
\ifdefined\pdfsuppressptexinfo \pdfsuppressptexinfo=-1 \fi

\newcommand{\niparagraph}[1]{\vspace{2pt}\noindent\textbf{#1}}

\newcounter{takeaway}
\newenvironment{takeawaybox}[1][]{%
  \refstepcounter{takeaway}%
  \ifx\\#1\\\else\label{#1}\fi
  \par
  \setbox0\hbox{gpy}%
  \ifdim\prevdepth<\dp0 \ifdim\prevdepth>-1000pt \kern\dimexpr\dp0-\prevdepth\relax\fi\fi
  \noindent
  \begin{tabular*}{\columnwidth}{@{}p{\columnwidth}@{}}
    \toprule
    \textbf{Takeaway \thetakeaway.} \itshape\ignorespaces
}{%
    \\ \bottomrule
  \end{tabular*}
  \par
}
\ifdefined\crefname\crefname{takeaway}{Takeaway}{Takeaways}\fi

\newcommand{\LB}{LingBot-World\xspace}
\newcommand{\MW}{minWM\xspace}
\newcommand{\CO}{Cosmos3~Nano\xspace}
\newcommand{\MG}{Matrix-Game~3\xspace}

%% file: authors.tex
\author{Jimin Lee}
\affiliation{
  \institution{KAIST}
  \city{Daejeon}
  \country{Republic of Korea}
}
\email{jmlee@casys.kaist.ac.kr}

\author{Sanghyeon Lee}
\affiliation{
  \institution{KAIST}
  \city{Daejeon}
  \country{Republic of Korea}
}
\email{leesh6796@casys.kaist.ac.kr}

\author{Hongbeen Kim}
\affiliation{
  \institution{KAIST}
  \city{Daejeon}
  \country{Republic of Korea}
}
\email{hbkim@casys.kaist.ac.kr}

\author{Jaehyuk Huh}
\affiliation{
  \institution{KAIST}
  \city{Daejeon}
  \country{Republic of Korea}
}
\email{jhhuh@kaist.ac.kr}

\renewcommand{\shortauthors}{Lee et al.}

%% file: sec1_introduction.tex
\section{Introduction}
\label{sec:intro}

\begin{figure}[t]
\centering
\includegraphics{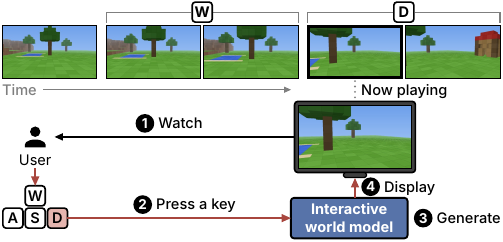}
\caption{An interactive world model. Each key press changes the next chunk of video that the model starts to generate.}
\label{fig:intro}
\vspace{-4pt}
\end{figure}

Simulated worlds have long been used to play games and to train robots and other agents before they act in the physical world~\cite{nvidia2026cosmos3}.
Building such a world has required writing its rules and creating its assets by hand, one world at a time~\cite{valevski2025gamengen}.
A world model replaces these hand-written rules with a neural network that learns, from recorded video, how a world responds to actions.
Given the current view, such as a game frame, and an action, such as a key press, the network generates the frames that follow.
Because it learns from video, a new world can begin from a single image or a text description~\cite{bruce2024genie,yang2024unisim}.
When a player or a training agent supplies actions during generation rather than in advance, as Figure~\ref{fig:intro} illustrates, the model is an interactive world model, the subject of this paper.

These models are moving into products.
Players explore game worlds that no designer created~\cite{bruce2024genie,valevski2025gamengen,google2026projectgenie,kanervisto2025wham}, and agents and robot policies train inside generated worlds~\cite{alonso2024diamond,yang2024unisim,nvidia2026cosmos3}.
Related models, known as world action models, also control robots by predicting the video of each motion as they plan it, and industry has begun to release such models, among them GR00T~2~\cite{ye2026dreamzero,nvidia2026gr00t2,nvidia2026corlblog}.
Serving these models has become a pressing question because current models are reported to reach real-time frame rates~\cite{valevski2025gamengen,parkerholder2025genie3,wang2026matrixgame3}.
An interactive world is generated anew for each user throughout the user's session, and operators report the resulting serving cost as an obstacle to wider deployment~\cite{odyssey2025odyssey1,decart2024oasis}.
Open releases of several such models now allow this cost to be measured outside the companies that build them~\cite{gao2026lingbotworld2,zhao2026minwm,wang2026matrixgame3,nvidia2026cosmos3}.

Once a user acts within it, a generated world must be sustained rather than merely produced, and sustaining it imposes two requirements.
First, the model must run in real time, generating each second of video within one second, or the video stalls.
We measure this requirement by the throughput of a session, the number of frames that it generates per second.
A session runs in real time when its throughput reaches the \emph{native frame rate}, the frame rate at which the model's video plays.
Second, the model must respond to each action soon after the user takes it.
We measure this requirement by the action-to-frame latency, the delay from an action to the first frame that reflects it.
In cloud gaming, player performance declines as this delay grows~\cite{claypool2014cloudgames}.
We treat both as serving metrics.

To raise throughput, developers spread each session over several GPUs~\cite{wang2026matrixgame3,gao2026lingbotworld2}.
Each model pairs a generative network with a decoder, which turns the network's compressed output into viewable frames.
Developers split the generative network among the GPUs, known as model parallelism, and also give the decoder its own GPU, an arrangement we call disaggregation.
One model is deployed with nine GPUs for a single session~\cite{wang2026matrixgame3}, although it fits in the memory of one GPU, as does every model we study.
The additional GPUs therefore serve throughput rather than memory capacity.
Existing evaluations, accordingly, describe performance by speed, either as the startup time before a new video shows its first frame~\cite{zhao2026minwm} or as a frame rate~\cite{parkerholder2025genie3,wang2026matrixgame3,gao2026lingbotworld2}.

However, a session that runs in real time can still respond slowly to its user.
A model generates video in short segments called chunks, and while the user watches one chunk, the model is already generating the next from the actions received so far.
An action that arrives during this generation cannot alter the chunk in progress and must also wait while the next chunk is generated.
For a model that generates each one-second chunk in exactly one second, a key press can therefore wait almost two seconds even though the video never stalls.
Finer chunks shorten this wait but lower throughput, because each kernel has too little parallel work to occupy the GPU and the host's fixed work per chunk is amortized over fewer frames.
They also drop fewer actions, because the serving runtime that we examine applies only the latest action that arrives before each chunk begins.
The chunk size thus trades latency against throughput.
Studies of video generation without user actions~\cite{golden2024ispass} and of world-state migration for a single model~\cite{li2026statefulworlds} leave open how additional GPUs and the chunk size together shape this trade-off.

To characterize this trade-off, this paper studies four open models, each served from its released code on NVIDIA H100 GPUs (\cref{sec:model}).
The models keep their world state, the information from earlier chunks that the next chunk builds on, in different forms: a cache of recent computations, earlier chunks fed back as input, or one frame of the preceding chunk.
Each form adds work at a different stage of producing a chunk, and a finding for one model therefore need not hold for another.
To find which stages limit throughput and latency, we divide the time of each chunk among stages such as running the generative network, decoding, and updating the world state, and examine each stage down to its kernels and memory use.
To measure the effect of additional GPUs and finer chunks, we vary both and replay recorded user input that reproduces the timing of real actions.

The paper makes four contributions:
\begin{list}{\textbullet}{\setlength{\leftmargin}{1.1em}\setlength{\labelwidth}{0.7em}\setlength{\labelsep}{0.4em}\setlength{\itemsep}{0pt}\setlength{\parsep}{0pt}\setlength{\topsep}{2pt}\setlength{\partopsep}{0pt}}
\item \textbf{Action-to-frame latency as a serving metric.} We add this latency to throughput as a serving metric and divide it into the wait for a chunk boundary and the time to render a chunk.
Across four models, stages lengthen the two terms unequally: decoding in \LB lengthens the wait by 1.8$\times$ but the render time by only about 30\% (\cref{sec:pipeline,sec:single}).
\item \textbf{Trace-driven characterization of user input.} We show from recorded input of games, exploration, and teleoperation that users change their actions every few hundred milliseconds, faster than a model at its released chunk size applies them, and many actions are therefore dropped (\cref{sec:serving:traces}).
\item \textbf{GPU arrangement and chunk size.} We show that disaggregation shortens mainly the wait for a boundary, and model parallelism helps only at coarse chunks.
A finer chunk shortens both terms but lowers throughput.
A second GPU therefore permits a finer chunk and a lower latency (\cref{sec:serving:parallel,sec:gran}).
\item \textbf{A serving policy from a few measured chunk sizes.} For a model that supports several chunk sizes, we choose the size together with the GPUs for a target frame rate and latency deadline.
\LB then sustains its native frame rate within a 1\,s deadline on two GPUs instead of the four that its released size needs.
Measuring the two finest sizes and the coarsest size of each arrangement suffices for this choice (\cref{sec:target}).
\end{list}

%% file: sec2_background.tex
\section{Background and Motivation}
\label{sec:bg}

\subsection{Interactive World Models}
\label{sec:bg:iwm}

\begin{figure}[t]
\centering
\includegraphics[width=\columnwidth]{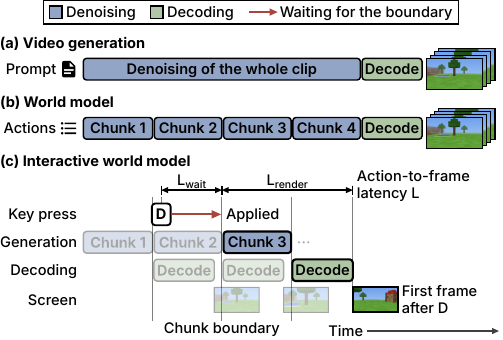}
\caption{Video generation, a world model, and an interactive world model, in which an action waits for a chunk boundary ($L_{\mathrm{wait}}$) and then for the first frame that it conditions ($L_{\mathrm{render}}$).}
\label{fig:overview}
\end{figure}

An \emph{interactive world model} generates video in response to actions that a player or a software agent supplies during generation~\cite{bruce2024genie,alonso2024diamond,valevski2025gamengen}.
It differs from earlier forms of video generation in when it receives its inputs and when its frames must be ready, as Figure~\ref{fig:overview} shows.
A video generation model generates a whole clip from a prompt before decoding it (Figure~\ref{fig:overview}~(a)).
A world model generates its video in short segments called \emph{chunks}.
It still receives all of its actions in advance and can decode its frames afterward (Figure~\ref{fig:overview}~(b)).
An interactive world model instead receives each action during generation (Figure~\ref{fig:overview}~(c)).
An action can therefore influence only the chunks not yet generated.
Because the user acts on what is shown, each chunk must also be decoded as soon as it is generated.

\begin{figure}[t]
\centering
\includegraphics[width=\columnwidth]{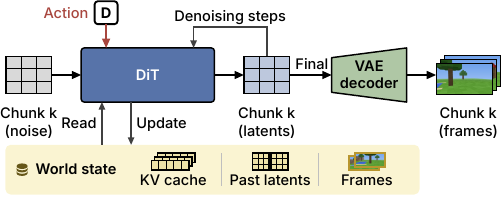}
\caption{Architecture of an interactive world model. Each chunk reads and updates a world state in one of three forms.}
\label{fig:arch}
\end{figure}

Each model we study is a latent video diffusion model~\cite{rombach2022ldm,blattmann2023alignlatents,wan2025wan} that generates its chunks autoregressively~\cite{chen2024diffusionforcing,yin2025causvid,huang2025selfforcing}.
As Figure~\ref{fig:arch} shows, its diffusion transformer (DiT)~\cite{peebles2023dit} produces each chunk conditioned on the user's action and on a world state.
Each chunk starts as noise in a compressed latent space, and the DiT divides these latents into tokens, analogous to those of language models.
Over several denoising steps, the DiT predicts less noisy latents from the current ones and from the two conditions.
A variational autoencoder (VAE)~\cite{kingma2014vae} decoder then converts the final latents into frames, which therefore reflect both conditions.
The length of a chunk, the \emph{chunk size}, is fixed when the model is configured.

\niparagraph{Action.}
An action is a low-dimensional tensor per frame, such as pressed keys and mouse motion, a camera pose as a $4\times4$ matrix, or a robot command.
Most models convert the action into an embedding with linear layers.
The action then enters the DiT either outside or inside self-attention.
Outside self-attention, the embedding scales and shifts the features of every token~\cite{gao2026lingbotworld2} or passes through a separate action module whose output is added to these features~\cite{wang2026matrixgame3}.
Inside self-attention, a second attention branch multiplies its queries, keys and values by the camera matrix~\cite{zhao2026minwm}, or the embeddings join the sequence as additional tokens~\cite{nvidia2026cosmos3}.

\niparagraph{World state.}
Each model carries a \emph{world state}, the information that lets the next chunk continue the same world.
In every model, the DiT reads the world state through self-attention as context for the tokens of the chunk being generated.
The world state takes one of three forms, as Figure~\ref{fig:arch} shows: cached keys and values of recent chunks (a KV cache)~\cite{gao2026lingbotworld2,zhao2026minwm}, past latents fed back as additional tokens~\cite{wang2026matrixgame3}, or a single conditioning frame~\cite{nvidia2026cosmos3}.
Which form a model can use depends on its attention pattern.
A block-causal DiT is causal across chunks and bidirectional within one, so past tokens never attend to a new chunk.
Their keys and values therefore stay unchanged and can be cached and reused~\cite{yin2025causvid,huang2025selfforcing}.
In a bidirectional DiT, past tokens also attend to the new chunk, so the past must be fed back and recomputed at every denoising step.
\LB and \MW are block-causal and keep a KV cache, whereas \MG and \CO are bidirectional and feed back past latents or the final frame of the previous chunk, respectively.

\subsection{The Action-to-Frame Pipeline}
\label{sec:pipeline}
\label{sec:events}

A served interactive world model produces its video in a loop over chunks, and this loop determines both the throughput of a session and its responsiveness to actions.
The model applies a new action only at the boundary between two chunks, and the applied action conditions every frame of the chunk that follows the boundary.
When several actions arrive between two boundaries, at most one of them is applied, and the others are \emph{dropped} and never take effect.

The \emph{throughput} of a session is the number of frames that it decodes per second of wall-clock time, which model reports quote as the frame rate.
Because the next chunk is generated while the current one plays, a session sustains the native frame rate only when each chunk takes no longer to produce than to play.
The time to produce a chunk is also the interval between two boundaries.
In single-GPU inference, this interval includes denoising, decoding, and the update of the world state.

The \emph{responsiveness} of a session, also called its \emph{interactivity}, is measured by the \emph{action-to-frame latency} $L$, the time from an action to the first frame that it conditions.
Because the model applies actions only at chunk boundaries, the latency has two terms,
\begin{equation}
L = L_{\mathrm{wait}} + L_{\mathrm{render}}
\label{eq:response}
\end{equation}
where $L_{\mathrm{wait}}$ is the wait for the boundary, which is shorter than the interval between two boundaries, and $L_{\mathrm{render}}$, the \emph{render term}, is the time to denoise the conditioned chunk and to decode its first frame.

The chunk size governs a \emph{latency--throughput trade-off}, because a chunk acts as a batch of consecutive frames that the model generates together and that an action can condition only as a whole.
The frames of a chunk share a \emph{per-chunk overhead}, time that does not shrink with the chunk, such as preparing and launching the chunk on the host.
A coarser chunk amortizes this overhead over more frames and raises the throughput, until the overhead becomes a small part of each chunk.
However, both $L_{\mathrm{wait}}$ and $L_{\mathrm{render}}$ become longer, as boundaries are farther apart and the conditioned chunk has more frames to denoise.

\label{sec:bg:requirements}
Which operating point on this trade-off suffices depends on the application.
An application's \emph{interactivity target} is the frame rate that it needs and a bound on $L$, analogous to a latency service-level objective.
Players of online games, for example, tolerate less delay for precise, time-critical actions than for coarse ones~\cite{claypool2006latency}.
Applications whose actions change often also need a minimum share of their actions to be applied rather than dropped, and this share falls as the interval between boundaries grows.

\subsection{The Need for Characterization}
\label{sec:motivation}

Prior work characterizes offline video generation~\cite{golden2024ispass} or reports the speed of world models~\cite{parkerholder2025genie3,wang2026matrixgame3,gao2026lingbotworld2}.
Both overlook three factors that govern interactivity, which lead to the following motivations.

\niparagraph{M1. Interactive latency comprises different costs than offline latency.}
In offline generation, a user waits for the whole video.
In interactive serving, however, a user waits only until each action shows up in a following chunk, so latency is experienced chunk by chunk.
An existing characterization breaks down the time to generate a whole video by operator type~\cite{golden2024ispass}, which does not apply to per-chunk latency.
\Cref{sec:single} therefore breaks down each chunk by stage in every model and places each stage relative to an action.

\niparagraph{M2. The pattern of user actions affects interactivity, and vice versa.}
The arrival time of an action sets how long it waits for the next boundary.
How often a user acts, in turn, depends on how quickly the model responds~\cite{mackenzie1993lag,claypool2006latency,ferrell1965remote}.
Existing analyses, however, consider only the speed of the model, not the pattern of user actions.
\Cref{sec:serving:traces} therefore replays recorded human input against each model's measured timings, both as recorded arrival times and under response-dependent timing scenarios.

\niparagraph{M3. Interactivity requires choosing the chunk size and the GPUs together.}
The chunk size sets the latency, but current evaluations measure throughput only at the released chunk size~\cite{wang2026matrixgame3,zhao2026minwm,gao2026lingbotworld2}.
A finer chunk lowers the latency but also the throughput, possibly below the native frame rate.
Deployments add GPUs per session to reach the native frame rate~\cite{wang2026matrixgame3,gao2026lingbotworld2}.
The resulting \emph{throughput headroom}, the throughput above that rate, may offset the execution cost of finer chunks.
\Cref{sec:serving:parallel} therefore measures both metrics under disaggregation and model parallelism, \cref{sec:gran} across chunk sizes for three of the four models, and \cref{sec:target} chooses the two together for a target.

%% file: sec3_methodology.tex
\section{Methodology}
\label{sec:model}

\subsection{Experimental Setup}
\label{sec:systems}
\label{sec:refpath}
\label{sec:platform}
\begin{table*}[t]
\centering
\caption{Interactive world model architectures and evaluation settings.}
\label{tab:systems}
\small
\setlength{\tabcolsep}{3pt}
\begin{adjustbox}{max width=\textwidth}
\begin{tabular}{@{}llrllrrrr@{}}
\toprule
Model & DiT & \begin{tabular}[b]{@{}c@{}}Size\\(layers$\times$width)\end{tabular} & Decoder & Action & Resolution & \begin{tabular}[b]{@{}c@{}}Native frame\\rate (fps)\end{tabular} & \begin{tabular}[b]{@{}c@{}}Frames\\per chunk\end{tabular} & \begin{tabular}[b]{@{}c@{}}Denoising\\steps\end{tabular} \\
\midrule
\LB 2.0~\cite{gao2026lingbotworld2} & Causal Wan2.1 & 1.7B (30$\times$1536) & Wan2.1 VAE, FP32 & Camera pose & 464$\times$832 & 16 & 16 (1.0\,s) & 4 \\
\MW~\cite{zhao2026minwm} & Causal Wan2.1 & 1.5B (30$\times$1536) & Wan2.1 VAE, BF16 & Camera path & 480$\times$832 & 16 & 16 (1.0\,s) & 4 \\
\MG~\cite{wang2026matrixgame3} & Bidirectional Wan, INT8 & 6.5B (30$\times$3072) & Pruned Wan2.2 VAE & Keys, mouse & 704$\times$1280 & 17 & 40 (2.35\,s) & 3 \\
\CO~\cite{nvidia2026cosmos3} & Qwen3-VL omni & 15B (36$\times$4096) & Wan2.2 VAE & Robot action & 256$\times$256 & 24 & 16 (0.67\,s) & 30 \\
\bottomrule
\end{tabular}
\end{adjustbox}
\end{table*}

We characterize each model as a server would run it: as an interactive session that executes the computation of its release, so that the measured costs are those of the model, not of a reimplementation.

\niparagraph{Models.}
Our workloads are four open interactive world models that together cover the three forms of world state and the three kinds of action (\cref{tab:systems}).
Each runs at the resolution, chunk size and denoising steps of its release, settings that differ across models by as much as a factor of ten, so comparisons between models concern released configurations rather than architectures alone.

\niparagraph{Serving runtime.}
Our serving runtime executes every model chunk by chunk, as an interactive session requires.
The releases of \MG and \CO already do so, whereas those of \LB and \MW decode frames only after generating the entire video, so a user cannot react to any frame during generation.
The runtime applies the latest action at every chunk boundary, maintains the world state between chunks, and decodes each chunk as soon as it is generated, while its frames remain bitwise identical to those of offline generation.

\niparagraph{Hardware.}
All measurements run on NVIDIA H100 SXM GPUs (80\,GB HBM3, 132 SMs); a session occupies one GPU unless disaggregation or model parallelism adds more, up to four, connected by NVLink.
Every model runs on PyTorch 2.10 with CUDA 12.8.

\niparagraph{Execution settings.}
We run each model in two execution settings, the settings of its release and a compiled execution without the host work that a server can avoid.
We characterize the pipeline under the first, which reflects the models as released, and evaluate serving choices under the second, in which avoidable overhead does not mask their effect.
The one change to the released settings is that attention runs FlashAttention-3~\cite{shah2024flashattention3}, the kernel version for Hopper GPUs, which every release supports.
At chunk sizes other than the released one, we measure only the execution cost.
This cost depends on tensor shapes, not on the trained weights.
A model trained at such a size with the same denoising steps and context therefore pays the cost we measure.
Such training is practical: a video model trained at one latent per chunk keeps the quality of its variant with three latents per chunk~\cite{huang2025selfforcing}.
Whether a given model keeps its quality at a size depends on its training, which we do not assess.
In both settings, a session on one GPU decodes each chunk before generating the next; only a disaggregated decoder runs asynchronously.

\subsection{Measurement}
\label{sec:metrics}

Our analyses proceed from the stages and kernels of one chunk to the throughput and latency of a session, and \cref{tab:metrics} lists the metrics of each analysis.
Both metrics derive from two per-chunk measurements, the interval between boundaries, $T$, and the render term, $L_{\mathrm{render}}$.
A session that produces a chunk of $N$ frames every $T$ seconds delivers $N/T$ frames per second, its throughput.
The session sustains the native frame rate $f_{\mathrm{native}}$ when $T \le T_{\mathrm{play}}$, where $T_{\mathrm{play}} = N/f_{\mathrm{native}}$ is the playback time of the chunk.

\begin{table}[t]
\centering
\caption{Analyses and their metrics.}
\label{tab:metrics}
\small
\setlength{\tabcolsep}{4pt}
\begin{tabular*}{\columnwidth}{@{\extracolsep{\fill}}lll@{}}
\toprule
Analysis & Metric (unit) & \S \\
\midrule
Stage breakdown & Share of GPU time per stage (\%) & \ref{sec:single:split} \\
Kernel roofline & Intensity (FLOP/byte), TFLOP/s & \ref{sec:single:ops} \\
World state & Memory (GiB), DiT work on past context (\%) & \ref{sec:single:state} \\
Action arrivals & Inter-arrival time (s) & \ref{sec:serving:traces} \\
GPU arrangement & Throughput (fps), latency bound (s) & \ref{sec:serving:parallel} \\
Chunk size & Median $L$ (s), throughput (fps) & \ref{sec:gran} \\
Performance model & $T$, $L_{\mathrm{render}}$ (s), prediction error (\%) & \ref{sec:cost_model} \\
Serving policy & GPU count, targets met (count) & \ref{sec:target:eval} \\
\bottomrule
\end{tabular*}
\end{table}

\niparagraph{Latency.}
The wait for a boundary and the share of dropped actions depend on when actions arrive, and we obtain both by replaying recorded human input on the measured $T$ and $L_{\mathrm{render}}$.
The replay starts each chunk as soon as the previous one is produced.
We replay the actions both at their recorded times and at times that follow the response of the model.
We report the median of $L$ over applied actions.
The latency $L$ excludes encoding, transfer, and display, and is therefore a lower bound on the latency that a user perceives.

\niparagraph{Timing.}
Every reported time is measured with the profiler disabled, in the steady state of a session.
Each configuration runs in its own process after an untimed warm-up that absorbs compilation and memory allocation, and we report the median of three sessions for most configurations.
Per-chunk times exclude the chunks before a session reaches its steady state, which attend to a partly filled cache and therefore run faster.

\niparagraph{Profiling.}
Profiled runs serve only to decompose the GPU time of a chunk by stage and to characterize its dominant kernels.
Nsight Systems traces the kernels and memory copies of each stage, and Nsight Compute, at a locked base clock, measures the floating-point operations, DRAM traffic and duration that place each dominant kernel on the roofline.
Because tracing slows host-side execution, we take from the trace only the GPU busy time, the time in which at least one stream executes a kernel or memory copy, and define host time as the remainder of the profiler-off chunk time.

%% file: sec4_pipeline.tex
\section{Inside the Action-to-Frame Pipeline}
\label{sec:single}

Interactive serving of a world model leaves the total GPU work nearly unchanged but determines which costs lie on the critical path from an action to its first frame.

\subsection{Pipeline Stages on the Critical Path}
\label{sec:single:split}
\label{sec:single:boundary}
\label{sec:single:phases}

\begin{figure}[t]
\centering
\includegraphics[width=\columnwidth]{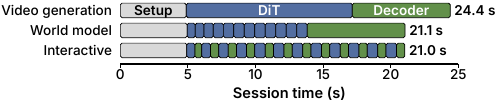}
\caption{One \LB session as video generation, a world model and an interactive world model, which decodes every chunk before starting the next.}
\label{fig:ladder}
\end{figure}

Under interaction, the stages of a chunk delay the effect of an action in two ways, as described in \cref{sec:pipeline}.
First, the action waits for the next boundary ($L_{\mathrm{wait}}$).
Every stage of a chunk, including the state update, delays this boundary.
Once applied, the action shows up only after its chunk is denoised and the first frame is decoded ($L_{\mathrm{render}}$).
Interaction changes only the order in which a session generates and decodes its chunks, not their total GPU work.\label{sec:single:ladder}\label{sec:bg:ladder}
A world model decodes all chunks after generation ends, whereas an interactive world model decodes each chunk before generating the next.
As Figure~\ref{fig:ladder} shows, a \LB session runs the same chunks and kernels in both cases and finishes in the same time.
\MW and \MG likewise keep the same GPU work.

\begin{figure}[t]
\centering
\includegraphics[width=\columnwidth]{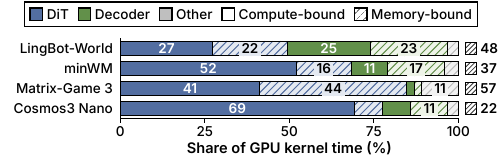}
\caption{GPU kernel time of each model by stage, split into compute-bound and memory-bound (hatched) kernels. The value after each bar is the memory-bound share (\%).}
\label{fig:phases}
\end{figure}

Within a chunk, the split of GPU time between the DiT and the decoder differs across models.
Figure~\ref{fig:phases} compares this split, not speed, because the models differ in resolution and native frame rate.
In \LB the two stages take nearly equal kernel time, whereas in the other models the DiT takes most of it.
Each chunk also spends host time, in which the GPU is idle, and this time is small in \LB and \MW but large in \MG and \CO.
\Cref{sec:serving} reduces it and counts the rest as per-chunk overhead.

\begin{takeawaybox}[takeaway:interaction_binds]
Interaction does not increase the total GPU work but changes what a user waits for.
After an action, a user now waits for the denoising and decoding of the chunk that reflects it.
\end{takeawaybox}

\subsection{Denoising}
\label{sec:single:ops}

\begin{figure}[t]
\centering
\includegraphics[width=\columnwidth]{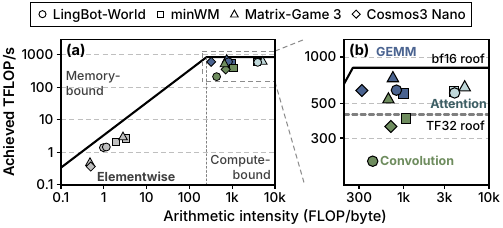}
\caption{Dominant DiT and decoder kernels on the roofline, one point per kernel class and model: (a) all classes, (b) the corner near the compute roofs.}
\label{fig:roofline}
\end{figure}

Denoising is the first stage on the critical path.
Each denoising step runs the DiT, which comprises matrix operations, such as linear layers (GEMMs) and attention, and elementwise operations, such as modulation, gating, rotary embedding, normalization and residual additions.
Figure~\ref{fig:roofline} places the dominant kernels of each class on the roofline.
As a chunk turns into many tokens, the matrix operations are compute-bound.
With thousands of tokens per chunk, three of the four models place their GEMMs well above the ridge.
The few hundred tokens of a \CO forward pass place its GEMMs near the ridge.
Finer chunks reduce the tokens per forward pass and the parallel work of each kernel, which \cref{sec:serving} examines.
The elementwise operations, in contrast, perform only a few operations per element at any chunk size and remain memory-bound.

\begin{figure}[t]
\centering
\includegraphics[width=\columnwidth]{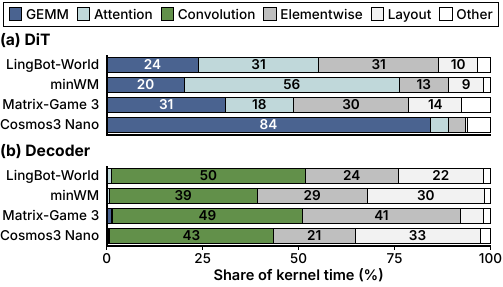}
\caption{Share of (a) DiT and (b) decoder kernel time by operator class. Colored classes are matrix operations, and the others move data.}
\label{fig:ops}
\end{figure}

In the time breakdown of Figure~\ref{fig:ops}~(a), the matrix operations take more than half of DiT time in most models.
Which of them takes more differs across models: attention in \MW and \LB, and GEMMs in \MG and \CO.
In \LB and \MG, however, the elementwise operations take about half of DiT time.

\begin{takeawaybox}[takeaway:chunk_time]
As a chunk turns into thousands of tokens, the matrix operations of denoising are compute-bound.
The elementwise operations between them remain memory-bound.
\end{takeawaybox}

\subsection{Video Decoding}
\label{sec:single:decode}

Decoding is the second stage on the critical path, and it can take as long as denoising.
Step distillation cuts denoising to a few steps per chunk, such as four in \LB.
The decoder, however, still processes every output pixel once per chunk, regardless of the step count.
As Figure~\ref{fig:phases} shows, the full VAE decoder of \LB thus takes as long as its DiT, whereas the pruned and distilled decoder of \MG stays minor even at a higher resolution.

The decoder expands compact latents into full-resolution feature maps, so about half of its time is memory-bound (hatched in Figure~\ref{fig:phases}).
Its convolutions reuse each weight across many pixels and lie above the ridge.
However, its normalization, activation, upsampling and layout operations just stream these feature maps through memory.
As a result, convolutions carry 99\% of the decoder's FLOPs but only about half of its kernel time, as Figure~\ref{fig:ops}~(b) shows.
The datatype also sets how many bytes it moves.
The fp32 decoder of \LB takes 1.7$\times$ the time per pixel of the same bf16 decoder in \MW.
\Cref{sec:serving:precision} therefore lowers its precision.

Decoding lengthens the interval between boundaries far more than the render term.
In \LB, it lengthens the interval by a factor of 1.8 but the render term by only about 30\%.
The interval includes the decoding of every frame in a chunk, whereas the render term includes only that of the first frame.
\Cref{sec:serving:decoder} therefore examines whether a separate stream or disaggregation removes decoding from the interval.

\begin{takeawaybox}[takeaway:decoding_overlap]
The decoder can take as long as denoising, due to memory-heavy operations.
Disaggregating the decoder can therefore help an action be reflected earlier.
\end{takeawaybox}

\subsection{World State}
\label{sec:single:state}
\label{sec:mem:state}

\begin{figure}[t]
\centering
\includegraphics[width=\columnwidth]{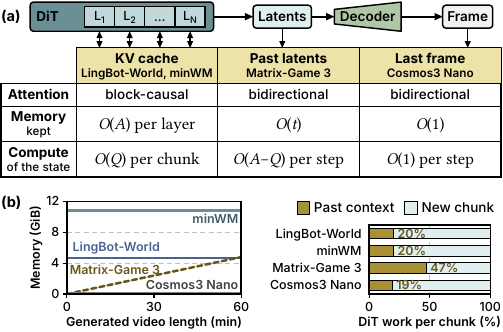}
\caption{(a) Where each model keeps its world state ($A$: attended latents, $Q$: chunk size, $t$: generated video length; step: denoising step). (b) Memory (dashed: derived) and DiT work.}
\label{fig:state}
\end{figure}

As \cref{sec:bg:iwm} describes, the attention pattern of a model decides the form of its world state.
Figure~\ref{fig:state} shows the three forms of world state and their memory and compute costs.
A block-causal model spends memory on a KV cache to avoid recomputing the past, whereas a bidirectional model recomputes the past to avoid storing it.

\niparagraph{Memory.}
In our measurements, no model is limited by memory capacity, since a whole session including its world state occupies less than half of the GPU memory.
The block-causal models keep a KV cache of only the recent latents that a chunk attends to.
Its footprint therefore stays fixed as generation continues, as Figure~\ref{fig:state}~(b) shows.
\MW keeps twice this footprint, because its second attention branch for the camera pose caches its own keys and values.
The bidirectional models instead store latents or a frame.
\MG feeds a fixed number of past latents back into each chunk.
It selects them by camera view from all earlier latents and therefore retains every latent.
This footprint grows only slowly, however, because latents are compact.
\CO keeps only the last frame of the previous chunk, which occupies almost no memory.

\niparagraph{Compute.}
Block-causal models compute the world state once per chunk, whereas bidirectional models recompute it in every denoising step, as Figure~\ref{fig:state}~(a) shows.
Figure~\ref{fig:state}~(b) shows the share of DiT work that this compute takes.
In \LB, one extra DiT pass over each finished chunk computes its keys and values and takes a fifth of the DiT time.
This pass runs before the next boundary and does not depend on the next action.
It therefore lengthens only the interval between boundaries.
In a bidirectional model, the recomputation falls in every step of the chunk that an action conditions and therefore lengthens the render term as well.
This recomputation takes nearly half of the DiT work in \MG and a fifth in \CO, depending on the amount of past context.

\begin{takeawaybox}[takeaway:state_memory]
The attention pattern determines when the world state is computed.
A block-causal model updates the state between chunks, whereas a bidirectional model recomputes it while an action waits.
\end{takeawaybox}

%% file: sec5_serving.tex
\section{Interactivity Across Serving Choices}
\label{sec:serving}

A server decides how a session uses the GPUs and how large each chunk is, two choices that the pipeline characterization fixed at the released configuration.
This section asks how far these choices shorten the action-to-frame latency while the session still sustains the native frame rate.
This latency also depends on when users act, and we therefore first characterize how users act.

\subsection{Action Traces}
\label{sec:serving:traces}

\begin{figure}[t]
\centering
\includegraphics[width=\columnwidth]{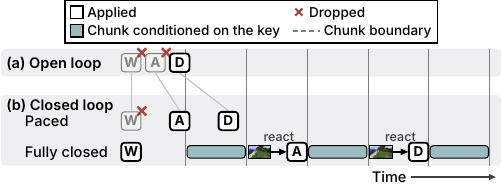}
\caption{The same three keys in open-loop and closed-loop traces; each chunk boundary applies only the latest key.}
\label{fig:closed_loop}
\end{figure}

An \emph{action trace}, a sequence of timestamped actions, describes how a user acts.
Because each boundary applies only the latest action, the arrival times of a trace determine both the wait of each action for a boundary and whether it is applied.
We therefore obtain the latency of applied actions by replaying traces against the measured $T$ and $L_{\mathrm{render}}$ of each configuration.
Figure~\ref{fig:closed_loop} shows two kinds of traces.
In an \emph{open-loop} trace, each action arrives at its recorded time, regardless of what the model shows.
In a \emph{closed-loop} trace, the user reacts to what the model shows, and a slower model therefore delays the next action.

\niparagraph{Open-loop traces.}
Three public datasets provide the recorded human input of our open-loop traces: game play from VPT~\cite{baker2022vpt}, world exploration from BASALT FindCave~\cite{milani2023bedd} and robot teleoperation from DROID~\cite{khazatsky2024droid}.
Each change of the held movement keys or of the commanded motion counts as one action; we use 194 VPT recordings (12.1\,h, 20\,Hz), 297 FindCave recordings (4.6\,h) and 130 DROID episodes (1.1\,h, 15\,Hz), drawn by hashing the file paths before computing any statistic.
We replay each trace at its recorded times and average the results over random offsets of the boundaries.

\begin{figure}[t]
\centering
\includegraphics[width=\columnwidth]{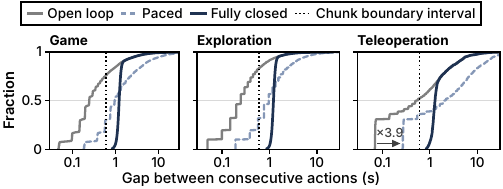}
\caption{Gaps between consecutive actions in each trace for \LB with disaggregation at the released chunk size, against the interval between chunk boundaries $T$.}
\label{fig:replay_gaps}
\end{figure}

\niparagraph{At the recorded pace, boundaries drop many actions.}\label{sec:serving:traces:rec}
Users change their actions every few hundred milliseconds, whereas even \LB with disaggregation reaches a boundary only every 0.6\,s, as Figure~\ref{fig:replay_gaps} shows.
The boundaries therefore drop a third to a half of the recorded actions, such as W and A in Figure~\ref{fig:closed_loop}~(a).
With this interval halved, to the shortest that we serve, the boundaries still drop a quarter of the actions.

\niparagraph{Closed-loop traces.}\label{sec:serving:closedloop}
Users act at the recorded pace, however, only when the response is as fast as that of the original application.
In the game, the interaction loop of a user, a reaction time~\cite{card1983psychology} plus one tick~\cite{baker2022vpt,milani2023bedd}, lasts about 0.3\,s, close to the median gap of the recording.
A world model responds several times more slowly, and its user waits for each response~\cite{jiang2026abotworld0,quevedo2026worldgym}.
Under such delays, users act less often, as studies of pointing, game play and remote manipulation report~\cite{mackenzie1993lag,claypool2006latency,ferrell1965remote}.
We therefore derive closed-loop traces, which preserve the recorded actions and their order but compute their arrival times from the response of each configuration.
In Figure~\ref{fig:closed_loop}~(b), the paced trace slows the recorded pace uniformly, whereas in the fully closed-loop trace the user waits for each response.
Together, they bound how often a user of a world model acts.

\niparagraph{Paced trace.}
The paced trace scales every recorded gap by the ratio of the loop with the model to the loop with the original application,
\begin{equation}
k = \frac{t_{\mathrm{r}} + L_{\mathrm{render}} + T/2}{t_{\mathrm{r}} + L_{\mathrm{game}}},
\label{eq:stretch}
\end{equation}
where $t_{\mathrm{r}}$ is the reaction time, $L_{\mathrm{render}} + T/2$ the mean latency of an action that arrives at a random time between boundaries, and $L_{\mathrm{game}} = 0.05$\,s the response time of the original application.

\niparagraph{Fully closed-loop trace.}
The fully closed-loop trace issues each action a reaction time after the user sees the first frame conditioned on the previous action.
When the recording pauses longer, the trace preserves that pause.
The reaction time is drawn per action around $t_{\mathrm{r}}$, because a fixed reaction time would place every action at the same point between boundaries.

\niparagraph{Under closed loop, most actions are applied.}
Both closed-loop traces move most gaps beyond the interval between boundaries.
The paced trace shifts each open-loop distribution of Figure~\ref{fig:replay_gaps} to longer gaps by the factor $k$, 3.9 for this configuration, without changing its shape.
It therefore still drops actions that a user issues in quick succession, such as W in Figure~\ref{fig:closed_loop}~(b), but applies 80--94\% of the actions across configurations.
The gaps of the fully closed-loop trace concentrate just above the loop with the model.
The model rather than the user therefore sets the pace of this trace.
This trace applies every action, because each action arrives after the response to the previous one.
A serving choice therefore changes the latency of each action rather than the share of applied actions.
Because no user study of a world model has yet measured how far its users act ahead of a response, we report the latency of applied actions under both traces.

\subsection{The GPU Arrangement}
\label{sec:serving:parallel}

Deployments add GPUs per session to raise the throughput to the native frame rate.
The added GPUs divide the work of a chunk either between the modules or within a module.
\emph{Disaggregation} runs the decoder on its own GPU, and \emph{model parallelism} splits one module over several GPUs.
This subsection asks which term of the latency each technique shortens.

On one GPU, $T$ contains the DiT and the whole decode of a chunk, whereas $L_{\mathrm{render}}$ contains the DiT and only the decode up to the first frame.
A technique therefore shortens a term only if it shortens the work inside that term.

\begin{figure}[t]
\centering
\includegraphics[width=\columnwidth]{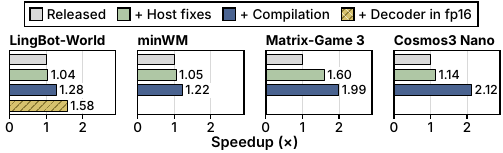}
\caption{Speedup over the released code as each change is added on one GPU.}
\label{fig:onegpu}
\end{figure}

\niparagraph{One-GPU baseline.}
\label{sec:serving:onegpu}
\label{sec:single:robust}
\label{sec:serving:precision}
Shortening the work on one GPU brings only two models to their native frame rate.
Removing host work and compiling the model shorten both terms, because they shorten the work of every module.
The host fixes remove host work that stalls each step, such as device synchronizations and file writes.
Compilation runs each module under its fastest working \texttt{torch.compile} mode.
In Figure~\ref{fig:onegpu}, host fixes and compilation together speed up every model by 1.22--2.12$\times$.
Only \CO, however, reaches its native frame rate with them.
\LB also reaches its native frame rate once its decoder runs in fp16, the last step in Figure~\ref{fig:onegpu}.

\subsubsection{Disaggregation}
\label{sec:serving:decoder}
\label{sec:serving:twogpu}
Disaggregation removes the decode from the interval but leaves the render term nearly unchanged.
Its gain therefore grows with the decoder's share of the time per chunk.
\label{sec:single:share}
On one GPU, the decodes of \LB overlap generation for under 3\% of the generation time even on a separate stream, because the matrix kernels of both modules occupy every SM.

\begin{figure}[t]
\centering
\includegraphics[width=\columnwidth]{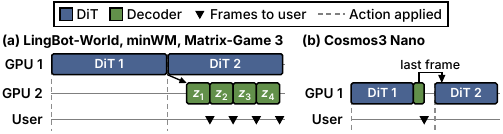}
\caption{The execution structure of each served model.}
\label{fig:exec}
\end{figure}

\begin{figure}[t]
\centering
\includegraphics[width=\columnwidth]{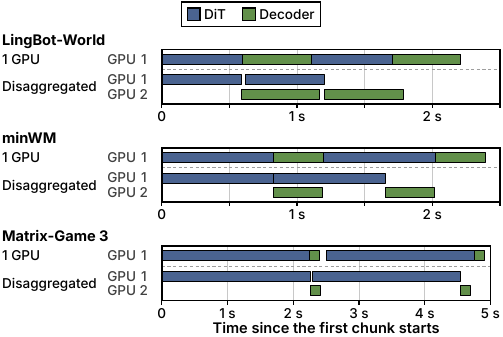}
\caption{Two chunks on one GPU and with the decoder on a second GPU (disaggregated) at the released chunk size, drawn from the measured time per chunk of each module.}
\label{fig:disagg}
\end{figure}

\niparagraph{A pipeline of two GPUs.}
With a second GPU for the decoder, the two modules form a pipeline.
In Figure~\ref{fig:exec}~(a), GPU~1 generates the next chunk while GPU~2 decodes the chunk before it.
In Figure~\ref{fig:disagg}, the interval of each model then becomes the longer of its two module times instead of their sum.
The interval therefore shortens most where the decoder takes the largest share of a chunk, by 44\% for \LB and by only 10\% for \MG.
\LB, \MW, and \MG then all reach their native frame rates.
\CO cannot disaggregate, because each of its chunks is conditioned on the last decoded frame of the previous chunk, as Figure~\ref{fig:exec}~(b) shows.

\niparagraph{Progressive decoding.}
The models already decode each chunk progressively.
Each model decodes a chunk in the smallest unit that its release allows.
In Figure~\ref{fig:exec}~(a), the frames of each unit therefore reach the user as soon as the unit is decoded.
The first frame thus waits only for the DiT and the decode of the first unit, with or without disaggregation.

\begin{takeawaybox}[takeaway:disagg]
The decoder's share of the time per chunk determines what disaggregation gains.
Disaggregation removes the decode from the interval but not from the render term.
\end{takeawaybox}

\subsubsection{Model Parallelism}
\label{sec:serving:mp}
Unlike disaggregation, splitting the DiT shortens both terms, because the DiT lies both inside the interval and on the path to the first frame.
To split the DiT, we use the released sequence parallelism (SP), in which each GPU holds all weights but only a subset of the tokens.
Because no release provides tensor parallelism (TP), we implement it ourselves by splitting the weights and heads of each layer between the GPUs.
A decoder split by height gives each GPU a horizontal band of every frame.

\begin{figure}[t]
\centering
\includegraphics[width=\columnwidth]{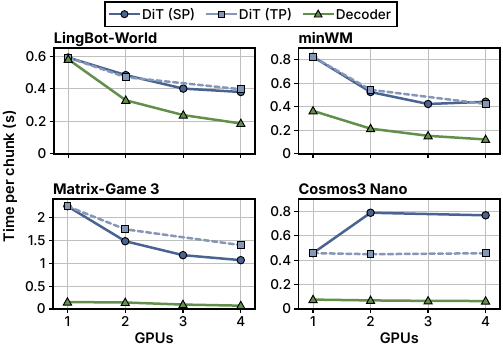}
\caption{Time per chunk of each module against the GPUs: the DiT under SP and TP, and the decoder split by height over the GPUs.}
\label{fig:twogpu}
\end{figure}

\niparagraph{Splitting a module.}
Splitting a module helps only while its work outweighs the communication between the GPUs, which does not shrink with each GPU's share of the work.
A split decoder exchanges only the boundary rows of each convolution, and in Figure~\ref{fig:twogpu} the decoders of \LB and \MW therefore run about 3$\times$ faster on four GPUs.
A split DiT, in contrast, exchanges the activations of all tokens in every block and helps only when it runs long on one GPU.
The two longest DiTs, those of \MW and \MG, halve on three or four GPUs.
The DiT of \LB gains only 1.6$\times$ on four, even though its decoder of the same length gains 3$\times$.

The DiT of \CO gains nothing from either split.
TP cannot speed up its steps, which wait on the host.
SP even slows it by about 70\%, because the release then recomputes and exchanges the text keys and values in every step.

\begin{figure}[t]
\centering
\includegraphics[width=\columnwidth]{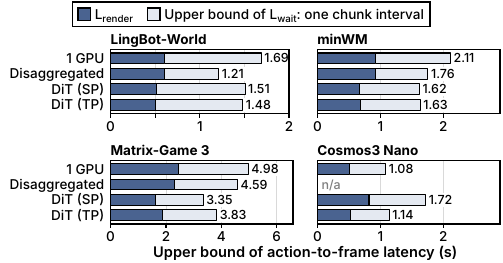}
\caption{Upper bound of the action-to-frame latency on one and two GPUs at the released chunk size: $L_{\mathrm{render}}$ plus one chunk interval $T$, the longest wait for a boundary.}
\label{fig:latency_terms}
\end{figure}

\niparagraph{Disaggregation or a split DiT.}
Because an applied action waits less than $T$ for its boundary, its latency stays below the \emph{latency bound} $L_{\mathrm{render}} + T$.
We compare the two techniques by this bound, which does not depend on the traces.
In Figure~\ref{fig:latency_terms}, disaggregation cuts mainly the interval, whereas a split DiT cuts both terms.
The split DiT still leaves the decode in the interval, however, because the first GPU decodes after the DiT.

The arrangement with the shortest bound on two GPUs therefore differs by model.
Disaggregation lowers the bound by the decode time, whereas a split DiT lowers it by about twice its DiT saving, once in each term.
The decode of \LB takes as long as its DiT, which two GPUs cut by only a fifth, and disaggregation therefore gives \LB the shorter bound.
Two GPUs cut about a third from the DiTs of \MW and \MG, and because twice this saving exceeds their decode, a split DiT gives them the shorter bound.
For \CO, neither split helps, and one GPU remains its best arrangement.

A finer chunk gives each GPU less work, and a split DiT then runs no faster than one GPU, while disaggregation still cuts the interval.
We therefore serve \LB and \MW with disaggregation when we vary the chunk size.

\begin{takeawaybox}[takeaway:decoder_critical_path]
The decode time and the time a split saves in the DiT decide how to use a second GPU.
Disaggregation shortens mainly the interval, whereas a split DiT shortens both terms while each GPU has enough work.
\end{takeawaybox}

\subsection{The Chunk Size Trade-off}
\label{sec:gran}
\label{sec:single:summary}

The remaining serving choice is the chunk size, which trades the latency of an applied action against throughput.
With the serving structures above, every model already sustains its native frame rate at its released size.
This subsection measures both sides and the per-chunk overhead that limits how small a chunk can be.

\niparagraph{How we vary the chunk.}
Each model runs on its serving structure: \LB and \MW with disaggregation, and \CO on one GPU with each chunk's last frame passed in memory.
We give a chunk size as the number of latents that one chunk generates.
These three models release chunks of four latents, and we run each from one to eight.
One latent holds four frames, and a released chunk therefore plays for 1\,s for \LB and \MW and for 0.67\,s for \CO.
A session sustains its native frame rate when it generates a chunk within this playback time, $T \le T_{\mathrm{play}}$.
\MG runs only at its released size and does not appear in the figures.
For sizes other than the released one, we measure timing only and do not assess output quality.

\subsubsection{What a Finer Chunk Buys}
\label{sec:gran:resp}

\begin{figure}[t]
\centering
\includegraphics[width=\columnwidth]{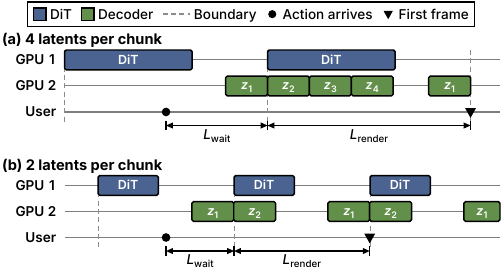}
\caption{Why a finer chunk responds sooner on the pipelined structure.}
\label{fig:chunk_response}
\end{figure}

A finer chunk shortens both terms of the latency of an applied action, as Figure~\ref{fig:chunk_response} shows for two chunk sizes of \LB.
It shortens $T$, and with it $L_{\mathrm{wait}}$, and leaves fewer latents to denoise, which shortens $L_{\mathrm{render}}$.
A finer chunk therefore lowers the latency bound $L_{\mathrm{render}} + T$.

\begin{figure}[t]
\centering
\includegraphics[width=\columnwidth]{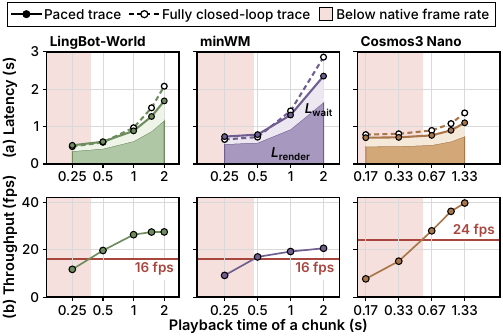}
\caption{A finer chunk lowers the median $L$, but only slightly once throughput falls below the native frame rate.}
\label{fig:g1}
\end{figure}

The median latency falls as the chunk shrinks, but more slowly at fine chunks, as Figure~\ref{fig:g1}~(a) shows.
In each panel, the darker area is $L_{\mathrm{render}}$, which is the same under both traces.
The distance from this area to the line of a trace is the $L_{\mathrm{wait}}$ of that trace.
The decrease slows because the per-chunk overhead accounts for a growing share of $T$ at fine chunks.
Below its released size, the $L_{\mathrm{render}}$ of \CO changes little.
When throughput exceeds the native frame rate, a finished chunk also waits for the previous chunk to finish playing before it is displayed.
$L$ ends before display and therefore excludes this wait.

The two traces differ only in $L_{\mathrm{wait}}$, and mainly at coarse chunks.
In the fully closed-loop trace, the user reacts to each response.
Because $L_{\mathrm{render}}$ is close to $T$, a response appears just as the next boundary passes.
The reaction therefore just misses this boundary.
At a coarse chunk, it then waits for most of the next interval, whereas a paced action waits for about half.

\begin{takeawaybox}[takeaway:inputs_per_admission]
The chunk size determines the latency bound $L_{\mathrm{render}} + T$, which holds however users act.
A finer chunk lowers both terms, but less once the per-chunk overhead dominates $T$.
\end{takeawaybox}

\subsubsection{What a Finer Chunk Costs}
\label{sec:gran:cost}

A finer chunk lowers throughput, because it pays the per-chunk overhead for fewer frames.
In Figure~\ref{fig:g1}~(b), every model falls below its native frame rate at its finest chunks.
The per-chunk overhead has two sources: GPU time that does not shrink with the chunk, and host work that repeats for every chunk.

\begin{figure}[t]
\centering
\includegraphics[width=\columnwidth]{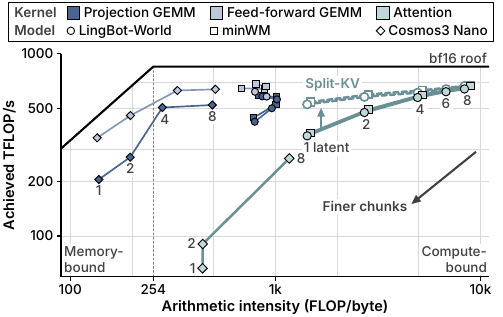}
\caption{GEMMs and attention per chunk size. Finer chunks lower every kernel; split-KV lifts attention.}
\label{fig:attn_idle}
\end{figure}

\niparagraph{GPU time that does not shrink.}\label{sec:gran:frag}\label{sec:gran:levers}
Part of each kernel's time does not shrink with the chunk once a fine chunk gives the kernel too little work.
Because a chunk launches nearly the same kernels whatever its size, this part recurs once per chunk.
In Figure~\ref{fig:attn_idle}, the GEMMs and attention of \LB and \MW stay compute-bound but fall below the roof as the chunk shrinks.
The GEMMs fall less than attention, and the feed-forward GEMMs change little.
Below its released size, the GEMMs of \CO become memory-bound.
Their time is then set by reading every weight once per forward, which does not shrink with the chunk.

Attention falls furthest below the roof, because it splits its work into a few large tiles per head.
At one latent per chunk, the attention of \LB has slightly more tiles than SMs, and its second round therefore leaves most SMs idle.
Split-KV also splits the key window, which fills these SMs and shortens the attention call by a third.
However, $T$ shrinks by only 4\%, because attention accounts for a small part of each chunk.

\niparagraph{Host work that repeats for every chunk.}\label{sec:gran:reenc}
The host work hardly depends on the chunk size, because the host runs the same launches, copies and Python code for every chunk.
At their finest chunks, the GPU of \LB and \MW waits on the host for about half of each chunk.
Removing such host work lowers the per-chunk overhead, as \MW shows.
In the released DiT of \MW, the host reads the cache write position back from the GPU at every layer.
This read forces the host to wait for the GPU before each launch.
Storing the position on the host lowers the per-chunk overhead of the DiT from 0.38 to 0.11\,s.
Figure~\ref{fig:g1} shows \MW with this change.

Because a finer chunk lowers both latency and throughput, the smallest chunk that sustains the native frame rate gives the lowest latency.
In Figure~\ref{fig:g1}~(b), this chunk is half of the released size for \LB and \MW and the released size for \CO.
\label{sec:gran:margin}
\LB and \MW reach it only through the throughput that disaggregation adds.
The next finer chunk falls below the native frame rate and lowers the median latency by only 0.05--0.10\,s.
At this chunk, $L_{\mathrm{render}}$ accounts for about two-thirds of the median latency.
Lower latency therefore requires a shorter $L_{\mathrm{render}}$, not a finer chunk.

\begin{takeawaybox}[takeaway:chunk_margin]
The per-chunk overhead determines the smallest chunk that sustains the native frame rate.
Throughput headroom, gained from another GPU or from less overhead, therefore permits a finer chunk and a lower latency bound.
\end{takeawaybox}

%% file: sec6_target.tex
\section{Meeting an Interactivity Target}
\label{sec:target}

A provider that serves an interactive world model decides how to run each session when it starts.
The application sets the target of the session: a frame rate to sustain and a deadline on the latency of an applied action.
A serving policy then chooses a configuration: a chunk size, a number of GPUs and their arrangement.
It uses as few GPUs as the target allows.
For a model that supports several chunk sizes, a policy that chooses the size together with the GPUs meets more targets with fewer GPUs than one that keeps the released size.

\subsection{Problem Formulation}
\label{sec:target:policy}

A target bounds the chunk size from both sides.
A session sustains a target frame rate $f$ when its throughput\footnote{$N$: frames per chunk; $T$: interval between chunk boundaries; $L_{\mathrm{render}}$: time to denoise the conditioned chunk and decode its first frame; $T_{\mathrm{play}} = N/f_{\mathrm{native}}$: playback time of a chunk at the native frame rate $f_{\mathrm{native}}$.} $N/T$ is at least $f$.
The target frame rate is at most the native frame rate.
A lower target frame rate plays the world proportionally slower.
The session meets the deadline $D$ when the latency bound $L_{\mathrm{render}} + T$ stays within $D$, however users act.
Because a finer chunk lowers both latency and throughput, the target frame rate sets the smallest chunk, and the deadline the largest.

The policy takes the configuration that meets both with the fewest GPUs and, among those, the lowest latency bound:
\begin{equation}
\begin{aligned}
\text{minimize}\quad & G,\ \text{then}\ L_{\mathrm{render}} + T\\
\text{subject to}\quad & N/T \ge f,\quad L_{\mathrm{render}} + T \le D,
\end{aligned}
\label{eq:policy}
\end{equation}
where $G$ counts the GPUs.
The policy needs $T$ and $L_{\mathrm{render}}$ at every chunk size it considers.

\subsection{Performance Model}
\label{sec:cost_model}

To supply $T$ at sizes that were not measured, we model the interval between boundaries of a chunk that plays for $T_{\mathrm{play}}$ as
\begin{equation}
T = F + c\,T_{\mathrm{play}} ,
\label{eq:cost}
\end{equation}
where $F$, the \emph{per-chunk overhead}, is paid once per boundary and $c$ is the cost per second of playback.
With disaggregation, generation and decoding each follow \cref{eq:cost}, and $T$ is the longer of the two.
A chunk that attends to itself bidirectionally, as in \CO, adds attention work that grows with the square of $T_{\mathrm{play}}$.
With a term in $T_{\mathrm{play}}^2$, the model fits the measured $T$ of \CO at every chunk size, which a line does not.
We model $L_{\mathrm{render}}$ by a line as well, because it consists mostly of denoising the conditioned chunk.
With these models, the policy solves \cref{eq:policy} over the window of chunk sizes that meet the target in each arrangement.

\label{sec:target:validation}%
The model needs measurements at only the finest sizes and one coarse size of each arrangement.
A line through two neighboring sizes predicts $T$ at the size between them within 6\%.
For sizes predicted before they ran, $T$ falls within 3.4\% and $L_{\mathrm{render}}$ within 3.2\%.
The line bends near the smallest chunk that sustains the native frame rate.
There, the slower stage of a disaggregated session changes, or $T$ stops shrinking.
The sizes there are therefore measured rather than predicted.
A new arrangement, GPU count or GPU type needs its own measurements.

\subsection{Evaluation}
\label{sec:target:eval}

\begin{figure}[t]
\centering
\includegraphics[width=\columnwidth]{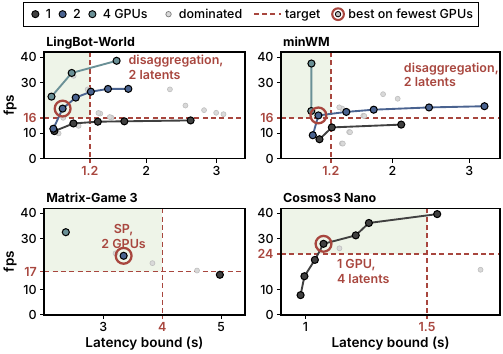}
\caption{Measured configurations and the policy's choice for one example target per model, whose region is shaded. Gray points are dominated by one on as many or fewer GPUs, and lines join chunk sizes of one arrangement.}
\label{fig:operating_points}
\end{figure}

\niparagraph{Example targets.}
In Figure~\ref{fig:operating_points}, the policy needs a second GPU for the example target of every model except \CO.
For \LB and \MW, one GPU with the released decoder falls below the native frame rate at every measured chunk.
The policy therefore takes disaggregation at two latents per chunk.
\MG has one chunk size and takes SP on two GPUs instead.
All four choices meet their deadlines even when frames also wait for playback.

\niparagraph{Choosing the chunk size with the GPUs.}
The policy meets many targets with fewer GPUs than a policy that keeps the released chunk size.
Because the released size is one of the policy's candidates, the policy never needs more GPUs.
We count how often it needs fewer GPUs over target frame rates from half to all of the native frame rate and deadlines from 0.8 to 5\,s.
The count treats every measured chunk size as supported.
For more than a third of the targets that \LB and \MW can meet, the policy needs fewer GPUs or meets a target that the released size cannot.
For example, \LB at 16 frames per second and a 1\,s deadline needs two GPUs at two latents per chunk but four at its released size.
The share of such targets grows as the target frame rate falls.
For \CO, whose released size already gives its lowest latency at the native frame rate, this holds for one target only.

\niparagraph{Choosing from a few measured sizes.}
A policy that measures only the two finest and the coarsest size of each arrangement chooses the same configuration as one that measures every size, for every target that \LB, \MW and \CO can meet.
One in five of these choices falls on a predicted rather than a measured size.
Measuring a middle size instead of the second-finest keeps about nine in ten choices the same.
The line then overestimates $T$ near the smallest chunk at which \MW sustains its native frame rate.
With either set of measured sizes, every chosen configuration meets its target when measured.

\niparagraph{Targets out of reach.}\label{sec:target:limits}\label{sec:target:hw}
Most targets out of reach ask for a deadline below the smallest latency bound that the model reaches.
\MG reaches no bound below 2.37\,s even on four GPUs, because it has one chunk size.
\MW and \CO reach their smallest bound at their finest chunks.
There, the per-chunk overhead makes up most of $T$.
Its source differs by model.
\LB loses it between chunks, in the hand-off to its decoder and the host work of the next chunk.
\MW and \CO lose it inside their steps, where the GPU waits for the host to launch the next kernel or denoising step.
Lowering the smallest bound therefore means removing this overhead.

%% file: sec7_discussion.tex
\section{Discussion}
\label{sec:impl}

\niparagraph{For model developers.}
The model determines which waits an applied action incurs, and a serving system can shorten these waits but cannot remove them.
The chunk sizes that a model supports limit the latency bound that serving can reach, and \MG, with a single size, leaves no finer chunk to choose.
The attention pattern decides whether the world state is computed while an action waits, and conditioning each chunk on a decoded frame, as in \CO, keeps the decode inside the interval.

\niparagraph{For serving systems and hardware.}
A serving system shortens a latency term only by shortening the work inside it.
Disaggregation shortens mainly the interval, whereas a split DiT shortens both terms while each GPU has enough work.
At the finest chunks, the per-chunk overhead makes up most of the interval, and a faster GPU shortens only its GPU part.
Lower latency at fine chunks therefore also requires less host work per chunk.

\niparagraph{For evaluation.}
A reported latency is meaningful only with the throughput and the action trace behind it, because a finer chunk lowers both latency and throughput, and the wait for a boundary depends on when users act.
We therefore recommend reporting the latency of applied actions with both, together with the bound $L_{\mathrm{render}} + T$, which holds however users act.

%% file: sec8_related_work.tex
\section{Related Work}
\label{sec:related}

\niparagraph{Optimizing world model inference.}
Several optimizations have been proposed for the video diffusion models on which world models build.
Distributed inference splits one generation across GPUs~\cite{li2024distrifusion}, caching reuses features across denoising steps~\cite{zhao2025pab,liu2025teacache}, and sparse attention skips most of the spatiotemporal attention~\cite{xi2025sparsevideogen,zhang2025sta}.
Hardware accelerators exploit sparsity or similarity across iterations~\cite{heo2025exion,kim2025ditto,ding2025vida}.
More recent work targets interactive world models.
Caching schemes reuse computation across chunks or according to the user's controls~\cite{zeng2026xcache,nawaz2026worldcache,song2026ctrlcache}, and serving systems schedule streaming sessions against latency targets or migrate a session with its state~\cite{feng2026streamdiffusionv2,jiang2026turboserve,xia2026slackserve,li2026statefulworlds}.
Our work complements them by identifying the costs between an action and its first frame.

\niparagraph{Characterization of generative AI workloads beyond LLMs.}
One study finds that convolution and temporal attention take large shares of text-to-image and text-to-video inference~\cite{golden2024ispass}.
Follow-up work extends this analysis to multimodal generation~\cite{lee2025multimodalgen}, and another study identifies the bottlenecks of text-to-image diffusion~\cite{cho2024ttidiffusion}.
Vision-language-action models, which run at batch one near a robot, have been shown to fall outside the design target of LLM serving~\cite{jung2027beyondllm}.
None of these workloads keeps generating while it applies incoming actions.
Benchmarks of interactive world models report generation throughput~\cite{ying2026wbench} or the response latency visible in the video~\cite{xu2026worldmark}.
To our knowledge, no prior work measures where the time between an action and its frame goes on the hardware, which we characterize across models and serving choices.

%% file: sec9_conclusion.tex
\section{Conclusion}
\label{sec:conclusion}

This paper characterizes interactive world model serving across four open models, showing how model components affect boundary intervals and rendering latency. We explore GPU parallelism and the latency–throughput trade-off of chunk size. These findings motivate joint selection of chunk size and GPU placement, guided by model dependencies and host–GPU execution balance, to sustain real-time generation with low server-side action latency.